\documentclass[
  aps,
  prl,
  reprint,
  superscriptaddress,
  amsmath,
  amssymb,
  longbibliography,
  nobalancelastpage
]{revtex4-2}

\usepackage{graphicx}
\usepackage{dcolumn}
\usepackage{bm}
\usepackage{xcolor}
\definecolor{lblue}{RGB}{0, 5, 165}
\usepackage[colorlinks=true, linkcolor=lblue, citecolor=lblue, urlcolor=lblue]{hyperref}
\usepackage{amsmath}
\usepackage{amssymb}
\usepackage{amsfonts}
\usepackage{amsthm}
\usepackage[scr=boondox]{mathalpha}
\usepackage{bbold}
\allowdisplaybreaks

\usepackage{fancyhdr}

\fancypagestyle{fancy}{
    \fancyhf{}
    \fancyhead[L]{\footnotesize\textsc{Podr\'apsk\'y \& Witzany}}
    \fancyhead[R]{\footnotesize\textsc{Separability of the Motion of Spinning Compact Binaries to 2.5 Post-Newtonian Order}}
    \fancyfoot[C]{\footnotesize\thepage}
    
}

\makeatletter
\renewcommand\paragraph{\@startsection{paragraph}{4}{\z@}%
  {0.5\baselineskip}
  {-\z@}
  {\normalfont\itshape}}
\makeatother

\newcommand{\parahead}[1]{\paragraph[#1]{#1---}}

\usepackage{bookmark}
\hypersetup{bookmarksdepth=paragraph, pdfpagemode=UseOutlines}

\newcommand{\Ord}{\mathcal{O}}
\newcommand{\PNText}[1]{\scalebox{0.8}{#1}\textsc{pn}}
\newcommand{\PNIndex}[1]{\scalebox{0.55}{#1}\textsc{pn}}
\DeclareRobustCommand{\PN}[1]{%
  \ifmmode
    \mathchoice
      {\PNText{#1}}{\PNText{#1}}{\PNIndex{#1}}{\PNIndex{#1}}%
  \else
    \PNText{#1}%
  \fi
}

\begin{document}
\title{Separability of the Motion of Spinning Compact Binaries to 2.5 Post-Newtonian Order}

\author{David Podrápský}
\email{david.podrapsky@matfyz.cuni.cz}
\affiliation{Institute of Theoretical Physics, Faculty of Mathematics and Physics,
Charles University, CZ-180 00 Prague, Czech Republic}

\author{Vojtěch Witzany}
\email{vojtech.witzany@matfyz.cuni.cz}
\affiliation{Institute of Theoretical Physics, Faculty of Mathematics and Physics,
Charles University, CZ-180 00 Prague, Czech Republic}

\begin{abstract}
Binaries composed of spinning compact objects such as black holes or neutron stars present a nontrivial dynamical system central to gravitational-wave astronomy. We separate the Hamilton-Jacobi equation for the Hamiltonian of this problem through 2.5 post-Newtonian order for arbitrary orbital and spin configurations, and arbitrary parameters of the system. The key step is to find a canonical transform into separation coordinates. In these, the Hamilton-Jacobi equation separates into a radial problem and a one-degree-of-freedom spin problem. The separated system has explicit commuting integrals, which are integrals of the full dynamics up to the neglected \PN{3} terms. Spin-induced quadrupoles that differ from the black-hole value do not break integrability at this order, in contrast to expectations set by the literature. This result provides a straightforward path to analytical solutions for the motion to be presented in a companion paper.
\end{abstract}

\maketitle
\thispagestyle{fancy}

\parahead{Introduction} Gravitational-wave observations already call for models of spinning compact binaries that are both eccentric and precessing \cite{Gayathri:2020coq,Hannam:2021pit,Romero_Shaw_2022,Romero_Shaw_2023,Gupte:2024jfe,Abac_2025}, and the next generation of detectors such as Einstein Telescope or LISA will make this need pressing \cite{Abac_2026ET,LISARedBook}. The early inspiral of such binaries is well described by the post-Newtonian (\PN{}) approximation, which systematically expands the equations of motion starting from a weak-field, slow-motion description of the binary \cite{Schafer_2018,Blanchet_2024}. Its conservative part can be reduced to a Hamiltonian system with five degrees of freedom: three orbital and two spin \cite{Damour:2001tu,Wu:2010mv,Witzany_25}. A closed-form solution of this system is the natural backbone of waveform models, since radiation reaction then acts as an almost adiabatic drift of its constants of motion.

For (anti-)aligned spins the spin sector is trivial, and the motion is known in closed form through \PN{4}~\cite{Tessmer_2010,Tessmer_2012,Trestini_26}. However, generic spin orientations ``turn on'' the spin degrees of freedom and make the problem complex. Early numerical studies reported chaos in the dynamics~\cite{Levin_2000,Levin_2003,Cornish_2003}, but it was later shown to be an artifact of the \PN{} truncation or to be confined to small separations~\cite{Schnittman_2001,Hartl_2005,Wu:2015rfa}. Indeed, the motion admits closed-form solutions at \PN{1.5}~\cite{Konigsdorffer_05,Cho_19,Tanay_23,Samanta_23}. Partial extensions beyond \PN{1.5}, without spin-spin coupling, and expanded about equal masses, have also been constructed~\cite{Tessmer:2013nk,Tessmer:2014vha}. Additionally, through \PN{2} five integrals in involution have been constructed for compact objects with black-hole spin-induced quadrupoles~\cite{Tanay_21}, although no explicit
solution has been derived from them. Most other analytic treatments rely on orbit averaging, which splits the \PN{2} spinning compact binary dynamics into a hierarchy of solvable equations for generic
configurations~\cite{Barker_75,Kesden_15,Gerosa_23,Fumagalli_23}. For black holes, Ref.~\cite{Colin_2026} recently combined these orbit-averaged \PN{2}
precession equations with \PN{1.5} short-period terms into a hybrid solution. Finally, in the large-mass-ratio limit the motion is integrable at leading order in the mass ratio to all \PN{} orders~\cite{Witzany:2019nml,Skoupy:2024uan,Witzany:2026eqc}, but once spin-induced quadrupoles are included, integrability again appears to be restricted to black holes~\cite{Ramond:2024ozy}.

The drawback of averaging is that the averaged equations are ill-defined on a dense set of resonances in phase space and can give qualitatively wrong solutions near them~\cite{Arnold_06}. Since averaging discards parts of the information about the dynamics, it also gives no indication of where in the inspiral these failures occur. Therefore, two questions arise: Can the motion at generic mass ratios be solved in closed form beyond \PN{1.5} without any averaging? And is this possible beyond black-hole binaries? 
In this Letter we answer both in the affirmative. We find a solution to the corresponding Hamilton-Jacobi (HJ) equation through \PN{2.5}, i.e., including the spin-squared and next-to-leading-order spin-orbit couplings, for generic masses, spin magnitudes and orientations, eccentricities, and arbitrary spin-induced quadrupole constants. To do so, we first construct canonical coordinates in which the \PN{1.5} problem separates directly and then solve \PN{2} and \PN{2.5} corrections iteratively. At each of these orders, the general strategy is to find a generating function for a near-identity transform that eliminates the oscillatory couplings between the degrees of freedom and then to solve the remaining separable problem. 

Even though the resulting equations can be interpreted as corresponding to \textit{formally} averaged variables, the near-identity transforms to the original variables are derived in closed form, so no information is lost. In other words, at this order, the dynamics are fully perturbatively integrable and exhibit neither problematic resonances nor chaos. From the solution of the Hamilton-Jacobi equation, it is straightforward to obtain the action variables, the fundamental frequencies, and the solution of the equations of motion in the form of a quasi-Keplerian parametrization, which we will present in an accompanying paper \cite{InPrepFullSol}.

\parahead{Setup} We work in the center-of-mass frame with the separation vector $\vec{x}$ and its conjugate momentum $\vec{p}$, $\{x_i,p_j\}=\delta_{ij}$, and the spins $\vec{S}_A$, $\{S_{A,i},S_{B,j}\}=\delta_{AB}\epsilon_{ijk}S_{A,k}$, $A,B=1,2$. With fixed spin magnitudes, the phase space is ten-dimensional. We use the masses $m_A$, $M=m_1+m_2$, $\mu=m_1m_2/M$, $\nu=\mu/M$, the coefficients $\sigma_{1}=1+3m_{2}/(4m_{1})$, $\sigma_2=1+3m_1/(4m_2)$, and the spin-induced quadrupole constants $C_A$ ($C_A=1$ for black holes~\cite{Poisson_98}, $C_A>1$ for neutron stars~\cite{Laarakkers_99}). Further, $r=|\vec x|$, $p_r=\vec{p}\cdot\vec{x}/r$, $\vec{L}=\vec{x}\times\vec{p}$, $\vec{K}=\vec{L}+\vec{S}_1$, and $\vec{J}=\vec{K}+\vec{S}_2$. The \PN{} orders can effectively be counted as $\Ord(1/c)=\Ord(S_A)=\Ord(\PN{0.5})$.

\par The dynamics of the system is governed to \PN{2.5} by the Hamiltonian
\begin{equation}
H=H_\mathrm{N}+H_{\PN{1}}+H_{\PN{1.5}}+H_{\PN{2}}+H_{\PN{2.5}},
\end{equation}
where $H_\mathrm{N}$ is the Newtonian Hamiltonian, and the corrections are labeled by their $\PN{}$ order with respect to it.

\par The leading-order spin-orbit interaction enters at $\PN{1.5}$. The spins are coupled to the orbital sector through their dot products with $\vec{L}$ with prefactors containing $r^{-3}$~\cite{Barker_75}.

\par The spin-spin interaction first appears in $H_{\PN{2}}$ alongside point-particle terms~\cite{Schafer_2018}. It is described by terms quadratic in each spin $S_A$ multiplied by the corresponding spin-induced quadrupole $C_A$, as well as a spin(1)-spin(2) term. These are coupled to prefactors with $r^{-3}$~\cite{Barker_75,Kidder_95,Poisson_98}.

\par $H_{\PN{2.5}}$ describes the next-to-leading-order spin-orbit interaction \cite{Tagoshi_01,Faye_06,Damour_08,Levi_2010}. We use the form of the Hamiltonian from~\cite{Levi_2015,Levi_2016} canonically equivalent to the ADM form~\cite{Damour_08}. Its radial prefactor contains third and higher negative powers of $r$ as well as a dependence on the radial momentum $p_r$.

\par We treat the conservative dynamics only. Radiation reaction also enters at \PN{2.5}, but it is dissipative and can be added later as a perturbation of the solution.

\par The solution relies on finding coordinates separating the HJ equation at a given order. First, we introduce the $JKL$ coordinates, which separate the \PN{1.5} problem trivially. We then use these to perturbatively solve the HJ equation at higher orders in two steps, first using a Fourier series decomposition to eliminate one coordinate, and then by direct separation.

\parahead{Separation at \PN{1.5}} To separate the HJ equation, it is useful to choose the coordinates so as to make the dynamics depend on as few of them as is practical. We do this by introducing the $JKL$ \emph{coordinates}, which can be viewed as a Deprit-type nodal chain \cite{deprit1983elimination}. Their canonical momenta are $L=|\vec{L}|$, $K=|\vec{K}|$, $J=|\vec{J}|$, and $\Pi=J_z$, which are conserved at \PN{1.5}, and $p_r$. Their conjugate positions are the angles $\phi,~\xi,~\psi,~\chi$, and the separation $r$ (End Matter Eq.~\eqref{eq:JKLpositions}). Note that the pair $(\chi,\Pi)$ describes only the choice of an extrinsic reference frame with respect to the total angular momentum, and drops out of the derivation.

\par The HJ equation at $\PN{1.5}$ separates in these coordinates trivially with the Ansatz for Hamilton's characteristic function $W(r,\phi,\xi,\psi)=W_{r,\PN{1.5}}(r)+L\phi+K\xi+J\psi$.

\parahead{The \PN{2} Hamilton-Jacobi equation} At $\PN{2}$, $J$ remains a constant of motion, but $L$ and $K$ do not. We thus look for new constants of motion $\tilde{L}$, $\tilde{K}$, such that when we take the \PN{1.5} limit of the HJ equation, we reproduce the \PN{1.5} result. Since $L$ appears already at the Newtonian level, we require $\tilde{L}-L=\Ord(\PN{2})$. On the other hand, $K$ appears first in the $\PN{1.5}$ Hamiltonian, with a $1/c^2$ prefactor, hence having $\tilde{K}-K=\Ord(\PN{1})$ is enough to reproduce the correct limit.

\par With such constants, we can solve the HJ equation perturbatively with the Ansatz:
\begin{equation}
    \label{eq:HJAnsatz}
    W=W_{r,\PN{1.5}}(r)+\tilde{L}\phi+\tilde{K}\xi+J\psi+W_{\PN{2}}(r,\phi,\xi).
\end{equation}
The equation then takes the form:
\begin{align}\begin{aligned}
    \label{eq:HJE2PN}
   &\sum_{i=r,\phi,\xi}a_i(r)\partial_i W_{\PN{2}}(r,\phi,\xi) 
   \\&=f^{\mathcal{A}}_{0,0}(r)+f^{\mathcal{C}}_{0,1}(r)\sin(\xi)+f^{\mathcal{A}}_{2,0}(r)\cos(2\phi)\\
   &+f^{\mathcal{B}}_{2,1}(r)\cos(\xi)\sin(2\phi)+f^{\mathcal{C}}_{2,1}(r)\sin(\xi) \cos(2\phi)\\
   &+f^{\mathcal{A}}_{2,2}(r)\cos(2\xi)\cos(2\phi)+f^{\mathcal{D}}_{2,2}(r)\sin(2\xi) \sin(2\phi), 
\end{aligned}\end{align}
where $a_i(r),f^{\bullet}_{n,k}(r)$ are functions of $r$ only. Since, on shell, $K=\tilde{K}+\partial_{\xi}W_{\PN{2}}$ (and similarly for $L$), we see that $\partial_{\xi}W_{\PN{2}}=\Ord(\PN{1})$, while the other derivatives are $\Ord(\PN{2})$.

\par The HJ equation \eqref{eq:HJE2PN} contains only a limited number of sine and cosine terms in the coordinates $\phi$ and $\xi$. One can thus in principle look for the solution $W_{\PN{2}}(r,\phi,\xi)$ in the form of a Fourier series in these coordinates:
\begin{align}\begin{aligned}
    \label{eq:FourierSeries}
    \sum _{n,k=0}^{\infty } \big[&\mathcal{A}_{n,k}(r)\cos (n\phi) \cos (k\xi) +\mathcal{B}_{n,k}(r)\sin (n\phi)\cos (k\xi)\\
    +&\mathcal{C}_{n,k}(r)\cos (n\phi)\sin (k\xi) +\mathcal{D}_{n,k}(r)\sin (n\phi)\sin (k\xi)  \big]. 
\end{aligned}\end{align}
These amount to only 13 ordinary differential equations with non-trivial right-hand sides. However, there is one crucial issue in applying this method:  the coefficients $\mathcal{A}_{0,1}$ and $\mathcal{C}_{0,1}$ are proportional to $1/(m_1-m_2)$, which would make the solution ill-behaved for comparable masses, even though formally correct as an asymptotic series for $m_1 \neq m_2$. Fortunately, we can break this problem into two parts motivated by the following lemma.

\parahead{Separation lemma} Let $(\boldsymbol{q},\boldsymbol{p})$ be canonical coordinates on a phase space with (perturbatively) Liouville integrable dynamics governed by a Hamiltonian $H(\boldsymbol{q},\boldsymbol{p})$. Let us denote the set of constants of motion that follow from the integrability as $\boldsymbol{\alpha}$, and let us suppose that there exists a perturbative solution of the HJ equation given by Hamilton's  characteristic function $W(\boldsymbol{q}|\boldsymbol{\alpha})=W_{\textrm{sep}}(\boldsymbol{q}|\boldsymbol{\alpha})+\epsilon W_{\textrm{mix}}(\boldsymbol{q}|\boldsymbol{\alpha})$ in a perturbation scheme expanding in $\epsilon$, where $W_{\textrm{sep}}$ is given as a sum of functions of only one coordinate. Then a near-identity coordinate transform $(\boldsymbol{q},\boldsymbol{p})\rightarrow(\boldsymbol{Q},\boldsymbol{P})$ described by a generating function of the second kind $F(\boldsymbol{q},\boldsymbol{P})=\boldsymbol{q}\cdot\boldsymbol{P}+\epsilon g(\boldsymbol{q},\boldsymbol{P})$ exists such that $W_{\textrm{sep}}(\boldsymbol{Q}|\boldsymbol{\alpha})$ constitutes the perturbative solution of the HJ equation for the new Hamiltonian $\tilde{H}(\boldsymbol{Q},\boldsymbol{P})$ to order $\epsilon$. This generating function is given by an on-shell condition $g(\boldsymbol{q},\boldsymbol{p}(\boldsymbol{q}|\boldsymbol{\alpha}))=W_{\textrm{mix}}(\boldsymbol{q}|\boldsymbol{\alpha})$. We provide a proof for the lemma in the End Matter. Even though it is closely related to the standard procedures in Poincaré-Lindstedt-Deprit perturbation theory \cite{Deprit_69,Arnold_06}, unlike the usual statements, this lemma avoids the use of action-angle variables and we were unable to find this precise form in the literature.

\par Since the $JKL$ coordinates were constructed so as to directly separate the HJ equation at \PN{1.5}, we try to separate the \PN{2} HJ equation by the Ansatz $W_{\PN{2}}=W_{\PN{2}}^{\textrm{sep},r}(r|E,\tilde{L},\tilde{K},J)+W^{\textrm{sep},\xi}_{\PN{2}}(\xi|E,\tilde{L},\tilde{K},J)+W_{\PN{2}}^{\textrm{mix}}(r,\phi,\xi|E,\tilde{L},\tilde{K},J)$. The mixed term is then assumed to fulfill Eq.~\eqref{eq:HJE2PN} with the  $f^{\mathcal{A}}_{0,0}$ and $f^{\mathcal{C}}_{0,1}$ terms removed. The trigonometric expansion \eqref{eq:FourierSeries} then leads to a simple closed-form solution for $W_{\PN{2}}^{\textrm{mix}}$ (Eq.~\eqref{eq:Wmix} in End Matter).

Then, using $W_{\PN{2}}^{\textrm{mix}}$ as in the Lemma generates a near-identity coordinate transform from the $JKL$ coordinates to a new set of coordinates which we will denote by adding hats to their old counterparts. The generating function of the second kind must be expressed in terms of the old positions and new momenta. This is, however, trivial for a near-identity transform, since, up to higher-order corrections, we may replace the constants of motion by the phase-space functions:
\begin{equation}
(E,\tilde{L},\tilde{K},J)\!\to\!(H_\mathrm{N}(\boldsymbol{q},\boldsymbol{p}),L,K,J)\!\to\!(H_\mathrm{N}(\boldsymbol{q},\hat{\boldsymbol{p}}),\hat{L},\hat{K},\hat{J}),
\end{equation}
where by $H_\mathrm{N}(\boldsymbol{q},\boldsymbol{p})$ we mean the Newtonian Hamiltonian expressed in the $JKL$ coordinates, and by $H_\mathrm{N}(\boldsymbol{q},\hat{\boldsymbol{p}})$ the same function with the new momenta swapped for the old ones. Because the transform is near-identity, evaluating $W_{\PN{2}}^{\textrm{mix}}$ on the old or new variables makes a difference only beyond \PN{2} order.

\par By the consistency criteria for the generating function of the second kind, and by virtue of a near-identity transform, we obtain, to $\PN{2}$ order:
\begin{equation}
    \hat{\boldsymbol{p}}=\boldsymbol{p}-\frac{\partial W_{\PN{2}}^{\textrm{mix}}(\boldsymbol{q},\boldsymbol{p})}{\partial\boldsymbol{q}},~\hat{\boldsymbol{q}}=\boldsymbol{q}+\frac{\partial W_{\PN{2}}^{\textrm{mix}}(\boldsymbol{q},\boldsymbol{p})}{\partial\boldsymbol{p}}.
\end{equation}

\par While this transform is, by the lemma above, enough to separate the HJ equation, it is in fact useful to perform another linear coordinate transform for the following reason.  \PN{2} accuracy requires the solution to give $\vec{x}(t)$ to \PN{2} order. Expressing $\vec{x}$ in the $JKL$ coordinates, and limiting ourselves to the Newtonian order, we find that $\vec{x}_{\mathrm{N}}=(r\sin{(\phi+\xi+\psi)},-r\cos(\phi+\xi+\psi),0)^{T}$, with the choice $\Pi=J,\chi=0$, while other combinations of the angles $\phi,\xi,\psi$ first appear at \PN{0.5} order of $\vec{x}$. This means that the solution must express the combination $\phi+\xi+\psi$ with \PN{2} accuracy, while other combinations need only be known to $\PN{1.5}$. In practical terms, this appears as two distinct corrections to $\phi$, $\hat{\phi}=\phi+\delta\phi_{\PN{1.5}}+\delta\phi_{\PN{2}}$, where $\delta\phi_{\PN{1.5}}$ is equal and opposite to the correction to $\xi+\psi$. 

To make the coordinate transform, and the meaning of the coordinates, more transparent, we perform another canonical transform:
\begin{align}
        R=\hat{r},~\Phi=\hat{\phi}+&\hat{\xi}+\hat{\psi},~\Xi=\hat{\xi},~\Psi=\hat{\psi},\\
    P=\hat{p}_r,~\Lambda=\hat{L},~&\Theta=\hat{K}-\hat{L},~\Gamma=\hat{J}-\hat{L}.
\end{align}
We shall refer to these coordinates as the $\Gamma\Theta\Lambda$ \emph{coordinates}. The explicit expressions for them are given in Eq.~\eqref{eq:GTLcoords} in the End Matter.

\par The Hamiltonian expressed in the $\Gamma\Theta\Lambda$ coordinates turns out to be independent of $\Psi$ and $\Phi$, hence $\Lambda$ and $\Gamma$ are \PN{2} constants of motion. The Hamiltonian, however, still depends on the coordinate $\Xi$. This dependence can structurally be written as:
\begin{equation}
    \label{eq:GTLHamiltonian}
    H(R,\Xi,P,\Theta,\Lambda,\Gamma)=H_{R}(R,P,\Lambda,\Gamma)+\frac{1}{R^3}H_{\Xi}(\Xi,\Theta,\Lambda,\Gamma).
\end{equation}

\par Finally, to obtain the solution in a convenient form, we perform yet another canonical transform $(\Xi,\Theta)\rightarrow(\Theta,-\Xi)$, which exchanges the roles of the coordinates as position and momentum, allowing us to use the Ansatz $W=W_R(R)+W_{\Theta}(\Theta)+\Lambda\Phi+\Gamma\Psi$, with the on-shell condition $\Xi=-W'_{\Theta}(\Theta)$. The separation of the HJ equation is manifest from the form of the Hamiltonian \eqref{eq:GTLHamiltonian}, and we may define the separation constant $\kappa=H_{\Xi}/\Lambda=R^3(E-H_{R})/\Lambda$.

\par To summarize, the five independent integrals of motion in involution to this order are: $H, \kappa, \Lambda,\Gamma,$ and $\Pi$; composed with the explicit coordinate maps, they are integrals of the original Hamiltonian up to \PN{2.5} terms in the following sense: The order at which their conservation is violated only impacts the relative separation of the binary and other physical observables at \PN{2.5} relative order and beyond. This implies different scalings of the error, as discussed in the End Matter for the generalized \PN{2.5} integrals.

\par The HJ equation separates into a radial equation and equation in $\Theta$. The radial equation yields, structurally:
\begin{equation}
    \label{eq:WRstructure}
    W'_R(R)^2=A+\frac{2B}{R}+\frac{C}{R^2}+\frac{D_1}{R^3}+\frac{D_2}{R^4}+\frac{D_3}{R^5}.
\end{equation}

\par The structure of the function $H_{\Xi}$ can be summarized as $H_{\Xi}=h_{(1)}\Theta+h_{(2)}\Theta^2-h_{(\textrm{sin})}\sqrt{S_1^2-\Theta^2}\sqrt{S_2^2-(\Gamma-\Theta)^2}\sin{\Xi}$,
hence the $\Theta$ equation reduces to:
\begin{equation}
    \label{eq:WTheta}
    W'_{\Theta}(\Theta)=\arcsin{\frac{\kappa\Lambda-h_{(1)}\Theta-h_{(2)}\Theta^2}{h_{(\textrm{sin})}\sqrt{S_1^2-\Theta^2}\sqrt{S_2^2-(\Gamma-\Theta)^2}}}.
\end{equation}
We provide the constant coefficients $A,B,C,D_1,D_2,D_3$ in Eq.~\eqref{eq:RadialCoefficients}, and $h_{(1)},h_{(2)},h_{(\textrm{sin})}$ in Eq.~\eqref{eq:HXiCoefficients} in the End Matter.

\par $W'_{R}(R)$ and its derivatives with respect to the constants of motion can be integrated with standard methods by introducing the eccentric anomaly $u$, the semi-major axis $a_R$, and eccentricity $e_R$ as $R=a_R(1-e_R\cos{u})$, and expressing the result in $u$ instead of $R$. On the other hand, obtaining the integrals for $W'_{\Theta}(\Theta)$ requires introducing elliptic integrals in the general case. 

\parahead{Separation at \PN{2.5}} The next-to-leading-order spin-orbit interaction does not depend on $\phi$ and leaves the structure of the $\phi$, $\xi$ harmonics in the Hamiltonian intact. Only the coefficients of the harmonics change because the $JKL$ transform of the \PN{1.5} and \PN{2} terms induces formal \PN{2.5} terms that can no longer be neglected. We therefore extend $W_{\rm mix}$ by the corresponding corrections through \PN{2.5} (End Matter). The resulting near-identity transform again eliminates $\Phi$ from the Hamiltonian. Since the new coordinates trivially extend the old ones and reduce to them at lower order, we retain the $\Gamma\Theta\Lambda$ notation. In them, the Hamiltonian reads
\begin{align}\begin{aligned}
    \label{eq:25PNNonsep}
    H&=H_{R}(R,P,\Lambda,\Gamma)+\frac{1}{R^3}H_{\Xi}(\Xi,\Theta,\Lambda,\Gamma)\\
    &+\frac{H_{\Xi,\PN{1.5}}}{6c^2R^3}\bigg[\frac{(34\nu-5)H_{\textrm N}}{\mu}\\
    &+\frac{GM(29\nu-25)}{R}-\frac{12\nu\Lambda^2}{\mu^2R^2}\bigg],
\end{aligned}\end{align}
with $H_{\textrm N}=P^2/(2\mu)+\Lambda^2/(2\mu R^2)-GM\mu/R$ and $H_{\Xi,\PN{1.5}}=2G(\sigma_1-\sigma_2)\Theta\Lambda/c^2$ is the leading term in $H_{\Xi}$. Hence, if we redefine $H_{R}$ by absorbing the last term
\begin{equation}
    \label{eq:25PNSep}
    H=H_{ R}( R, P, \Lambda, \Gamma,H_{\Xi,\PN{1.5}}(\Xi,\Theta))+\frac{1}{ R^3}H_{ \Xi}( \Xi, \Theta, \Lambda, \Gamma),
\end{equation}
then the Hamiltonian is perturbatively separable with the separation constant $\kappa=H_{\Xi}/\Lambda$ used to replace $H_{\Xi,\PN{1.5}}$ in $H_{R}$, and with the same Ansatz as we used at \PN{2}. The resulting radial equation keeps the form of Eq.~\eqref{eq:WRstructure} with corrected coefficients (End Matter Eq.~\eqref{eq:dD}). The function $W'_{\Theta}(\Theta)$ becomes
\begin{equation}
    \label{eq:WTheta25}
    \arcsin\!\frac{\kappa\Lambda-h_{(1)}\Theta-h_{(2)}\Theta^2-h_{(3)}\Theta^3}{\big(h_{(\textrm{sin})}+h_{(\textrm{sin},1)}\Theta\big)\sqrt{S_1^2-\Theta^2}\,\sqrt{S_2^2-(\Gamma-\Theta)^2}},
\end{equation}
where $h_{(1)}$, $h_{(2)}$, $h_{(\textrm{sin})}$ acquire \PN{2.5} corrections and $h_{(3)}$, $h_{(\textrm{sin},1)}$ are new (End Matter Eqs.~\eqref{eq:dh} and \eqref{eq:dhsin}). The integration of the $W_R'$ equation stays qualitatively the same as at \PN{2}, while the integration of $W'_{\Theta}$ now involves a sextic and its solution can no longer be expressed in terms of elliptic integrals without a \PN{} re-expansion. We will report on the full solutions of the characteristic function in the accompanying paper \cite{InPrepFullSol}.

\parahead{Discussion} The conservative motion of a generic spinning binary is thus formally separated through \PN{2.5}, for any spin-induced quadrupoles. This delivers the concrete result whose \textit{existence} was implied by finding a sufficient number of commuting integrals of motion of the black-hole binary \PN{2} system \cite{Tanay_21} and, additionally, extends it to binaries including neutron stars and the \PN{2.5} order. From this, it is straightforward to obtain actions, fundamental frequencies, and closed-form solutions to the equations of motion expressed in a quasi-Keplerian formulation. We will present these results in a companion paper \cite{InPrepFullSol}.

Previous \PN{} results established integrability for black-hole
quadrupoles at \PN{2}~\cite{Tanay_21}. Additionally, in the large-mass-ratio limit integrability appears to be
restricted to black-hole spin-induced quadrupoles~\cite{Ramond:2024ozy}. On the other hand, the \textit{orbit-averaged} \PN{2}
equations were recently shown to be integrable for arbitrary spin-induced
quadrupoles~\cite{Colin:2026fvz}. This suggests, but does not imply, the integrability
of the full dynamics, since averaging removes the orbital phases and any resonances
involving them. Here we confirm that the full dynamics are perturbatively integrable
for arbitrary quadrupoles, and we extend this result through \PN{2.5}. The separated
Hamiltonian is Liouville integrable, with the five commuting integrals $H$, $H_\Xi$,
$\Lambda$, $\Gamma$, and $\Pi$. We performed the corresponding numerical check of the constants of motion, described in the End Matter.

What about resonances? The failure of our formalism near resonances would appear as singularities in the solution of the characteristic function $W$ due to coupling between degrees of freedom. The only function that is a mixed function of coordinates is $W_{\rm mix}$ in Eq.~\eqref{eq:Wmix} in the End Matter. It has a smooth closed form through \PN{2.5}, which corresponds to the stated integrability property. It is an open question whether the system may be nonintegrable at a higher \PN{} order, starting possibly as early as \PN{3}.

Three applications follow. First, in action-angle form, the leading radiation reaction makes the actions drift slowly. At leading adiabatic order, their rates follow from averaging the radiation-reaction force over the invariant tori, while the angles advance with the instantaneous frequencies. This two-timescale scheme \cite{Hinderer_08} is a route to computationally efficient waveforms for precessing, eccentric inspirals \cite{Klein_18}. Second, the actions can be matched to those of other regimes, such as the extreme-mass-ratio limit \cite{Witzany_25}, as input for spin-precessing effective-one-body models \cite{Damour_08EOB}, and compared with self-force precession data \cite{Akcay_17,Kavanagh_17} at higher orders. Third, the action-angle formalism invites the question whether one could generalize the canonical self-force formalism of \cite{Grant:2024ivt} to investigate radiation reaction on spinning binaries described in the \PN{} expansion.

On the other hand, \PN{2.5} represents a good place to stop the conservative analysis and reconsider its ultimate goals. This is because at \PN{2.5} the radiation-reaction force not captured by the Hamiltonian enters directly in the equations of motion. Up to \PN{2} in the inspiral phase, one can apply a purely adiabatic evolution scheme, but from \PN{2.5} onward, radiation reaction stops being purely adiabatic, and this aspect becomes more and more important as the orders grow. As such, it becomes less meaningful to speak of integrability and closed-form solutions to the conservative equations of motion, since the radiation-reaction terms may break the integrability properties and thus make the analysis physically irrelevant. Any development beyond this point should thus revisit the formalism and include radiation-reaction forces following, e.g., the pseudo-Hamiltonian approach to self-force of Ref. \cite{Lewis:2025ydo}.

\parahead{Data availability} We provide the explicit expressions for the Hamiltonian in defining, $JKL$, and $\Gamma\Theta\Lambda$ coordinates, as well as explicit transforms between the coordinates, as Supplemental \emph{Wolfram Mathematica} code in \verb|SeparabilityExpressions.wl|. Additionally, we provide a supplemental \emph{Wolfram Mathematica} notebook \verb|ConstantsOfMotion.nb| which reproduces the numerical tests reported in the End Matter. 

\parahead{Acknowledgements}
\begin{acknowledgments}
The work on this Letter was supported by the Czech Science Foundation grant 26-23696S.
\end{acknowledgments}

\bibliography{refs}

\appendix
\section*{End matter}

\parahead{Proof of the lemma}\label{sec:proof}Let $\boldsymbol\alpha(\boldsymbol q,\boldsymbol p)$ denote the constants of motion as phase-space functions. We take $g(\boldsymbol q,\boldsymbol p)=W_{\rm mix}(\boldsymbol q|\boldsymbol\alpha(\boldsymbol q,\boldsymbol p))$, so that $g(\boldsymbol{q},\boldsymbol{p}(\boldsymbol{q}|\boldsymbol{\alpha}))=W_{\rm mix}(\boldsymbol{q}|\boldsymbol{\alpha})$ on shell. Since $g$ enters at $\Ord(\epsilon)$, the zeroth-order $\boldsymbol\alpha(\boldsymbol q,\boldsymbol p)$ suffice. The generating function gives $\boldsymbol{p}=\boldsymbol{P}+\epsilon\,\partial_{\boldsymbol{q}}g$ and $\boldsymbol{Q}=\boldsymbol{q}+\epsilon\,\partial_{\boldsymbol{P}}g$. Since $\boldsymbol{P}=\boldsymbol{p}+\Ord(\epsilon)$,
\begin{equation}
\label{eq:EMmap}
\boldsymbol{P}=\boldsymbol{p}-\epsilon\,\partial_{\boldsymbol{q}}g(\boldsymbol{q},\boldsymbol{p}),\quad
\boldsymbol{Q}=\boldsymbol{q}+\epsilon\,\partial_{\boldsymbol{p}}g(\boldsymbol{q},\boldsymbol{p}),
\end{equation}
up to $\Ord(\epsilon^2)$. On shell, $\boldsymbol{p}=\boldsymbol{p}(\boldsymbol{q}|\boldsymbol{\alpha})=\partial_{\boldsymbol{q}}W_{\rm sep}+\epsilon\,\partial_{\boldsymbol{q}}W_{\rm mix}$. Differentiating the on-shell condition with respect to $q_i$ at fixed $\boldsymbol\alpha$ gives
\begin{equation}
\partial_{q_i}W_{\rm mix}=\partial_{q_i}g+\textstyle\sum_j\partial_{p_j}g\,\partial_{q_i}\partial_{q_j}W_{\rm sep}+\Ord(\epsilon).
\end{equation}
Inserting both into Eq.~\eqref{eq:EMmap},
\begin{align}
P_i&=\partial_{q_i}W_{\rm sep}+\epsilon\textstyle\sum_j\partial_{p_j}g\,\partial_{q_j}\partial_{q_i}W_{\rm sep}+\Ord(\epsilon^2)\notag\\*
&=\partial_{Q_i}W_{\rm sep}(\boldsymbol{Q}|\boldsymbol{\alpha})+\Ord(\epsilon^2),
\end{align}
where we recognized the Taylor expansion of $\partial_{q_i}W_{\rm sep}$ evaluated at $\boldsymbol{Q}=\boldsymbol{q}+\epsilon\,\partial_{\boldsymbol{p}}g$. Since $W_{\rm sep}$ is a sum of functions of one coordinate each, $P_i$ depends on $Q_i$ alone. The transform is time independent, so $\tilde H(\boldsymbol{Q},\boldsymbol{P})=H(\boldsymbol{q},\boldsymbol{p})$, and on shell $\tilde H(\boldsymbol{Q},\partial_{\boldsymbol{Q}}W_{\rm sep}(\boldsymbol{Q}|\boldsymbol{\alpha}))=H(\boldsymbol{q},\partial_{\boldsymbol{q}}W(\boldsymbol{q}|\boldsymbol{\alpha}))+\Ord(\epsilon^2)=E(\boldsymbol\alpha)+\Ord(\epsilon^2)$. Hence $W_{\rm sep}(\boldsymbol{Q}|\boldsymbol{\alpha})$ solves the HJ equation of $\tilde H$ to $\Ord(\epsilon)$. \hfill$\square$

\parahead{$JKL$ coordinates}\label{sec:JKL}The momenta are $L=|\vec{L}|$, $K=|\vec{K}|$, $J=|\vec{J}|$, $\Pi=\hat{z}\cdot\vec{J}$, $p_r$, and the conjugate angles are
\begin{align}
\phi&=\arctan\bigl[\vec{x}\cdot(\vec{K}\times\vec{L}),\,\vec{x}\cdot\bigl(L\vec{K}-L^{-1}(\vec{K}\cdot\vec{L})\vec{L}\bigr)\bigr],\notag\\*
\xi&=\arctan\bigl[\vec{S}_1\cdot(\vec{J}\times\vec{K}),\,\vec{S}_1\cdot\bigl(K\vec{J}-K^{-1}(\vec{J}\cdot\vec{K})\vec{K}\bigr)\bigr],\notag\\*
\psi&=\arctan\bigl[\vec{S}_{2}\cdot(\hat{z}\times\vec{J}),\,\vec{S}_2\cdot\bigl(J\hat{z}-J^{-1}(\hat{z}\cdot\vec{J})\vec{J}\bigr)\bigr],\notag\\*
\chi&=\arctan\bigl(\hat{x}\cdot\vec{J},\,\hat{y}\cdot\vec{J}\bigr),\label{eq:JKLpositions}
\end{align}
and $r$, with $\arctan(x,y)=\arg(x+iy)$.  Up to constant shifts, the $\phi,\xi,\psi$ coordinates match the angles in the corresponding Deprit chain \cite{deprit1983elimination}. The coordinates are formally degenerate in the aligned-spin limit $\vec{L}\parallel\vec{S}_1$ or $\vec{L}+\vec{S}_1 \parallel\vec{S}_2$. Additionally, the $\Pi = J$ or $\hat{z}\parallel \vec{J}$ limit represents a coordinate singularity. All of these can be shown to be removable coordinate singularities; we discuss this in more detail in the companion paper \cite{InPrepFullSol}.

\parahead{The generator $W_{\rm mix}$}\label{sec:Wmix}We use the orbital triad $\vec n=\vec x/r$, $\vec\ell=\vec L/L$, $\vec\lambda=\vec\ell\times\vec n$, the spin components $\mathscr{s}^{(v)}_A=\vec v\cdot\vec S_A/m_A$ with $\vec{v}$ in the triad, the vectors $\boldsymbol{\mathscr{s}}^{(v)}=(\mathscr{s}^{(v)}_1,\mathscr{s}^{(v)}_2)^T$, $\boldsymbol{\mathscr{s}}^{(v)}_1=(\mathscr{s}^{(v)}_1,0)^T$, $\boldsymbol{\mathscr{s}}^{(v)}_2=(0,\mathscr{s}^{(v)}_2)^T$, the matrix $\boldsymbol{C}=\left(\begin{smallmatrix}C_1&1\\1&C_2\end{smallmatrix}\right)$, and
\begin{align}
\mathcal{X}_A&=\boldsymbol{\mathscr{s}}^{(n)}_A\!\cdot\boldsymbol{C}\cdot\boldsymbol{\mathscr{s}}^{(\lambda)}+\boldsymbol{\mathscr{s}}^{(\lambda)}_A\!\cdot\boldsymbol{C}\cdot\boldsymbol{\mathscr{s}}^{(n)},\notag\\*
\mathcal{D}_A&=\boldsymbol{\mathscr{s}}^{(n)}_A\!\cdot\boldsymbol{C}\cdot\boldsymbol{\mathscr{s}}^{(n)}-\boldsymbol{\mathscr{s}}^{(\lambda)}_A\!\cdot\boldsymbol{C}\cdot\boldsymbol{\mathscr{s}}^{(\lambda)},
\end{align}
$\mathcal{X}=(\mathcal{X}_1+\mathcal{X}_2)/2$, $\mathcal{D}=\mathcal{D}_1+\mathcal{D}_2$. The $n=2$ modes of the HJ equation come only from the spin-spin coupling, whose $n=2$ part is $3GM\mu\,\mathcal{D}/(4c^2r^3)$; the spin-orbit couplings do not depend on $\phi$ at any order. With $E\to H_{\textrm N}$, the solution of these modes is
\begin{equation}
\label{eq:Wmix}
W_{\rm mix}=\frac{\mu}{2Lc^2}\Big[\Big(\frac{L^2}{\mu r^2}-H_{\textrm N}\Big)\mathcal{X}+\frac{Lp_r}{2\mu r}\mathcal{D}\Big],
\end{equation}
which satisfies $\{W_{\rm mix},H_{\textrm N}\}=-3GM\mu\,\mathcal{D}/(4c^2r^3)$ identically. Evaluated with the exact vectors, Eq.~\eqref{eq:Wmix} is $W^{\rm mix}_{\PN{2}}+W^{\rm mix}_{\PN{2.5}}$ through \PN{2.5}: the \PN{2.5} part is the next order of the spin geometry, since $S_A,\Theta,\Gamma=\Ord(1/c)$.

\parahead{$\Gamma\Theta\Lambda$ coordinates}\label{sec:GTL}The map $\boldsymbol{q}\to\boldsymbol{q}+\partial_{\boldsymbol p}W_{\rm mix}$, $\boldsymbol{p}\to\boldsymbol{p}-\partial_{\boldsymbol q}W_{\rm mix}$ in the $JKL$ variables, followed by the linear map of the main text, gives $R=r+\partial_{p_r}W_{\rm mix}$, $\Phi=\phi+\xi+\psi+(\partial_L+\partial_K+\partial_J)W_{\rm mix}$, $\Xi=\xi+\partial_KW_{\rm mix}$, $\Psi=\psi+\partial_JW_{\rm mix}$, $P=p_r-\partial_rW_{\rm mix}$, $\Lambda=L-\partial_\phi W_{\rm mix}$, $\Theta=K-L+(\partial_\phi-\partial_\xi)W_{\rm mix}$, and $\Gamma=J-\Lambda$, since $\partial_\psi W_{\rm mix}=0$. With $\mathcal{A}_X=(H_{\textrm N}-\tfrac{L^2}{\mu r^2})\mathcal{D}_X+\tfrac{Lp_r}{\mu r}\mathcal{X}_X$ and $\mathcal{B}_X=(H_{\textrm N}-\tfrac{L^2}{\mu r^2})\mathcal{X}_X-\tfrac{Lp_r}{\mu r}\mathcal{D}_X$ for $X=1,2,12$, where $\mathcal{X}_{12}$, $\mathcal{D}_{12}$ are $\mathcal{X}_2$, $\mathcal{D}_2$ with $\boldsymbol{\mathscr{s}}^{(v)}_2\to(0,\mathscr{s}^{(v)}_1)^T$,
\begin{align}
R&=r+\frac{\mathcal{D}}{4c^2r}-\frac{p_r\mathcal{X}}{2Lc^2},\notag\\
\Phi&=\phi+\xi+\psi+\frac{\mu}{2L^2c^2}\Bigg[H_{\textrm N}\mathcal{X}+\frac{\vec L\cdot\vec S_1}{2L^2}\mathcal{B}_1\notag\\*
&+\frac{\vec L\cdot\vec S_2}{2L^2}\Big(\mathcal{B}_2+\frac{2m_1}{m_2}\mathcal{B}_{12}\Big)\Bigg],\notag\\
\Xi&=\xi+\frac{\mu\big(K^2\,\vec L\cdot\vec S_1\,\mathcal{B}_1+\frac{m_1}{m_2}\vec K\cdot\vec S_1\,\vec L\cdot\vec S_2\,\mathcal{B}_{12}\big)}{2LKc^2|\vec L\times\vec S_1|^2}\notag\\*
&-\frac{\vec K\cdot\vec J}{KJ}(\Psi-\psi),\notag\\
\Psi&=\psi+\frac{\mu J\big(\vec K\cdot\vec S_2\,\mathcal{B}_2-\frac{m_1}{m_2}S_2^2\mathcal{B}_{12}\big)}{2Lc^2|\vec K\times\vec S_2|^2},\notag\\
P&=p_r+\frac{p_r\mathcal{D}}{4c^2r^2}+\Big(\frac{L}{2c^2r^3}+\frac{GM\mu^2}{2Lc^2r^2}\Big)\mathcal{X},\notag\\
\Lambda&=L-\frac{\mu(\mathcal{A}_1+\mathcal{A}_2)}{2Lc^2},\notag\\
\Theta&=K-L+\frac{\mu}{2Lc^2}\Big(\mathcal{A}_1+\frac{m_1\vec L\cdot\vec S_2}{m_2L^2}\mathcal{A}_{12}\Big),\notag\\
\Gamma&=J-\Lambda.\label{eq:GTLcoords}
\end{align}
With the exact vectors, these are the derivatives above, exactly for $R$, $\Xi$, $\Psi$, $P$, $\Lambda$, $\Gamma$ and through \PN{2.5} for $\Phi$, $\Theta$.

\parahead{Coefficients of the separated equations}\label{sec:coefficients}Through \PN{2}, the coefficients of Eq.~\eqref{eq:WRstructure} are
\begin{align}
\label{eq:RadialCoefficients}
A&=2E\mu+\frac{(1-3\nu)E^2}{c^2}-\frac{\nu(1-4\nu)E^3}{c^4\mu},\notag\\
B&=GM\Big[\mu^2+\frac{(4-\nu)E\mu}{c^2}+\frac{(2-2\nu+\nu^2)E^2}{c^4}\Big],\notag\\
C&=-\Lambda^2+\frac{G^2M^2\mu}{c^2}\Big[(6+\nu)\mu+\frac{15E}{c^2}\Big],\notag\\
D_1&=-2\mu\kappa\Lambda+\frac{G\mu}{c^2}\Big[2\sigma_1S_1^2+2\sigma_2(S_2^2-\Gamma^2-2\Gamma\Lambda)-\Lambda^2\notag\\*
&-\frac{C_1m_2^2S_1^2+C_2m_1^2(S_2^2-3\Gamma^2)}{2m_1m_2}\Big]\notag\\*
&+\frac{GM}{c^4}\Big[\frac{(17+5\nu+4\nu^2)G^2M^2\mu^2}{2}-\frac{\nu(1+\nu)E\Lambda^2}{\mu}\Big],\notag\\
D_2&=-\frac{\nu(1+3\nu)G^2M^2\Lambda^2}{c^4},\quad D_3=\frac{3\nu^2GM\Lambda^4}{4c^4\mu^2},
\end{align}
and the functions in Eq.~\eqref{eq:WTheta} are
\begin{align}
\label{eq:HXiCoefficients}
\frac{c^2h_{(1)}}{G}&=\frac{3C_{2}m_1\Gamma-2m_2\Gamma+4m_2\sigma_1\Lambda}{2m_2}-2\sigma_2(\Gamma+\Lambda),\notag\\*
\frac{c^2h_{(2)}}{G}&=\sigma_2-\frac{3C_2m_1^2-4m_1m_2+3C_1m_2^2-4\sigma_1m_1m_2}{4m_1m_2},\notag\\*
\frac{c^2h_{(\textrm{sin})}}{G}&=2\sigma_2-\frac{1}{2}.
\end{align}
At \PN{2.5}, $A$, $B$, $C$ are unchanged, and $D_i\to D_i+\delta D_i$ with
\begin{align}
\delta D_1&=\frac{3Gm_1^2\Gamma}{2c^2M\Lambda}\big(S_1^2-C_2S_2^2+C_2\Gamma^2\big)-\frac{(1+16\nu)E\kappa\Lambda}{3c^2}\notag\\*
&-\frac{G(m_1^3+26m_1^2m_2+36m_1m_2^2+8m_2^3)E\Gamma\Lambda}{2c^4m_2M^2},\notag\\
\delta D_2&=\frac{G^2m_1(m_1^3-29m_1^2m_2-45m_1m_2^2-8m_2^3)\Gamma\Lambda}{2c^4M^2}\notag\\*
&+\frac{(1-23\nu)GM\mu\kappa\Lambda}{3c^2},\notag\\
\delta D_3&=\frac{3G(4m_1+5m_2)\Gamma\Lambda^3}{2c^4m_2M}+\frac{4\kappa\Lambda^3}{c^2M}.\label{eq:dD}
\end{align}
In $W'_\Theta$, $h_{(i)}\to h_{(i)}+\delta h_{(i)}$ for $i=1,2,\textrm{sin}$, and we introduce $h_{(3)},~h_{(\sin,1)}$:
\begin{align}
\delta h_{(1)}&=\frac{3G}{4c^2\Lambda}\Big[\Big(\frac{m_1}{m_2}+\frac{C_1m_2}{m_1}\Big)S_1^2\notag\\*
&+\Big(\frac{(1-C_2)m_1}{m_2}+2\Big)S_2^2+\Big(\frac{(3C_2-1)m_1}{m_2}-2\Big)\Gamma^2\Big],\notag\\
\delta h_{(2)}&=\frac{3G\big((3-3C_2)m_1+4m_2\big)\Gamma}{4c^2m_2\Lambda},\notag\\
h_{(3)}&=\frac{3G\big((C_2-2)m_1^2-2m_1m_2-C_1m_2^2\big)}{4c^2m_1m_2\Lambda},\label{eq:dh}
\end{align}
and
\begin{align}
\delta h_{(\textrm{sin})}&=\frac{3G\big((1-2C_2)m_1+m_2\big)\Gamma}{4c^2m_2\Lambda},\notag\\*
h_{(\textrm{sin},1)}&=-\frac{3G\big((1-C_2)m_1+2m_2\big)}{2c^2m_2\Lambda}.\label{eq:dhsin}
\end{align}

\begin{figure}[h!]
  \includegraphics[width=\columnwidth]{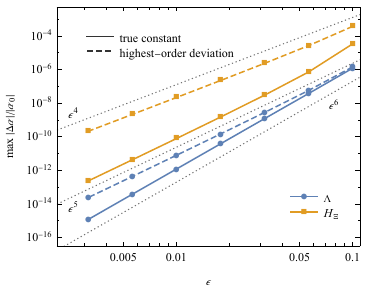}
  \caption{Relative error $\Delta\Lambda/\Lambda_0$ (blue lines) and $\Delta H_\Xi/H_{\Xi,0}$ (orange lines) versus $\epsilon$. The dashed lines trace the constants of motion with a highest-order error introduced, and the dotted lines trace the powers of $\epsilon$.}
  \label{fig:conservation}
\end{figure}

\parahead{Numerical Verification} We performed a numerical verification of the constancy of the integrals of motion to the expected \PN{} order. This is automatic for $H$, and since $\vec{J}$ is a constant vector through \PN{2.5}, it also follows for $\Pi$, and we only need to verify the constants $H_{\Xi}$ (or $\kappa$) and $\Lambda$ ($\Gamma=J-\Lambda$ then follows). We did this by expressing the constants of motion in the defining coordinates and evolving them using the $\PN{2.5}$ Hamiltonian for 2 orbits, reading off the highest deviation from the initial value $\alpha_0$, $\Delta\alpha/\alpha_0$. We then rescaled the initial data with $\epsilon$ as $\vec{x}\rightarrow\vec{x}/\epsilon^2$, $\vec{p}\rightarrow\epsilon\vec{p}$ with spins held fixed, and plotted the result for changing value of $\epsilon$. Since the constant $\Lambda$ describes the orbital motion and enters the evolution at leading Newtonian order, for $\PN{2.5}$ accuracy, we expect the error to behave as $\Delta\Lambda/\Lambda_0=\Ord(\PN{3})=\Ord(\epsilon^6)$. On the other hand, $H_{\Xi}$ describes spin effects, and enters $\vec{x}$ only at \PN{0.5}, hence we require $\Delta H_{\Xi}/H_{\Xi,0}=\Ord(\PN{2.5})=\Ord(\epsilon^5)$. We also plotted the constants of motion after introducing a highest-order difference from the derived formulas, see Fig. \ref{fig:conservation}. The result meets the expectation with the $\Lambda$ error behaving as $\epsilon^{6.00}$ for the true constant, and as $\epsilon^{5.02}$ with the highest-order error. For $H_{\Xi}$, the test gave $\epsilon^{5.03}$ for the true constant, and $\epsilon^{4.01}$ after introducing an error. The test was performed on an eccentric trajectory (Newtonian eccentricity $e\approx0.25$) with generic spin orientations, spin-induced quadrupole coefficients ($C_1=4$, $C_2=6$), and masses ($m_1=0.6$, $m_2=0.4$, in units $M=c=G=1$). We provide a supplemental \emph{Wolfram Mathematica} notebook \verb|ConstantsOfMotion.nb| which reproduces the tests.

\end{document}